\documentclass[journal]{IEEEtran}

\usepackage{cite}
\usepackage{graphicx}
\usepackage{booktabs}
\usepackage{tabularx}
\usepackage{array}
\usepackage{tikz}
\usetikzlibrary{arrows}
\usepackage[caption=false,font=footnotesize]{subfig}
\usepackage[hidelinks]{hyperref}

\newcolumntype{Y}{>{\raggedright\arraybackslash}X}
\definecolor{vblue}{RGB}{37,99,155}
\definecolor{vorange}{RGB}{205,112,38}
\definecolor{vgreen}{RGB}{47,132,92}
\definecolor{vgray}{RGB}{92,100,112}
\definecolor{vlightblue}{RGB}{232,241,249}
\definecolor{vlightorange}{RGB}{250,239,226}
\definecolor{vlightgreen}{RGB}{232,245,238}
\definecolor{vlightgray}{RGB}{242,244,246}

\title{Physical AI-Native 6G Networks: Bidirectional Co-Design of Physical and Wireless Intelligence}
\author{Sige Liu, \IEEEmembership{Member, IEEE}, Kezhi Wang, \IEEEmembership{Seniro Member, IEEE}, Yuanyan Song, and Merouane Debbah, \IEEEmembership{Fellow, IEEE}%
\thanks{\IEEEcompsocthanksitem S. Liu, K. Wang and Y. Song are with the Department of Computer Science, Brunel University of London, Uxbridge UB8 3PH, U.K. (e-mail: sige.liu@brunel.ac.uk; yuanyan.song@brunel.ac.uk; kezhi.wang@brunel.ac.uk).}
\thanks{\IEEEcompsocthanksitem Merouane Debbah is with the KU 6G Research Center, Department of Computer and Information Engineering, Khalifa University, Abu Dhabi, United Arab Emirates (e-mail: merouane.debbah@ku.ac.ae).}
}

\begin{document}

\bstctlcite{mainV4ComMagControl}

\maketitle

\begin{abstract}
This paper introduces Physical AI-native 6G networks (PAI-6G), a paradigm that embeds physical-world understanding and action-oriented intelligence into wireless network design and operation.
Specifically, wireless networks integrate sensing, communication, and computing to support environmental perception and coordinated physical actions, while PAI helps networks interpret physical states, predict time-varying connectivity, and orchestrate network operations.
To this end, we develop a PAI-native wireless framework that enables bidirectional coordination between physical functions and wireless network operation, where PAI describes candidate actions together with their communication requirements for network evaluation, whereas the network leverages these specifications to determine feasible communication support, facilitate admission control, optimize resource scheduling and allocation, and provide action-native feedback to guide these operations. 
We present a case study of controlled robotic manipulation, showing that this closed-loop coordination achieves higher task-success rates than fixed-action baselines under evaluated wireless service degradation. 
We then discuss research challenges in action representation, timely network feedback, multi-agent coordination, and trustworthy interaction between PAI and wireless networks.

\end{abstract}


\section{Introduction}
Integrating Physical AI (PAI) with 6G networks opens new opportunities for both coordinated physical interaction and environment-aware wireless operation.
Recent advances in embodied AI, including vision-language-action (VLA) models and world models, are strengthening the links between multi-modal perception, prediction of physical dynamics, and action planning~\cite{liu_embodied_2025,kim_openvla_2025}.
By incorporating sensing, communication, and computing, 6G can enable PAI agents to share environmental observations, access distributed intelligence, and coordinate physical actions~\cite{11098465}.
In turn, PAI can bring environment-aware reasoning and predictive decision-making to wireless networks, enabling them to anticipate connectivity changes and coordinate network operations~\cite{liang_synergetic_2025, liu_embodied_2025}. 
These complementary capabilities motivate PAI-native 6G networks (PAI-6G), where physical-world understanding and action-oriented intelligence become integral to wireless network design and operation.

Realizing this vision requires closer integration between PAI and wireless networks. On the one hand, existing wireless networks are designed to satisfy diverse quality-of-service (QoS) requirements, including data rate, latency, and reliability. However, these communication-centric metrics alone do not fully capture how network performance affects the feasibility and outcomes of physical actions performed by intelligent agents. On the other hand, translating PAI’s environmental awareness, predictive reasoning, and collaborative decision-making into actionable inputs for network control and resource management remains a significant challenge.
In a real-world scenario, a PAI agent may need to choose between a time-critical action and a more delay-tolerant alternative. The distinct communication requirements of these actions can provide valuable context for network resource allocation, while network feedback on latency, reliability, or congestion conditions can influence the agent's decision, including whether to proceed, adapt, or temporarily defer the action.
%This motivates a PAI-6G interaction framework where action requirements and physical objectives inform network decision-making, while action-specific network feedback guides the agent's planning and action selection. Such a bidirectional interaction enables communication-aware intelligence and intelligence-aware networking.
This calls for a new PAI-6G interaction paradigm, where physical action requirements and task objectives shape network decision-making, and action-aware network feedback guides agent behavior prior to action execution. 
% Such a bidirectional interaction establishes the foundation for truly intelligent and adaptive wireless systems.

Existing research provides several foundations for this coordination. 
Task-oriented communication considers how information delivery contributes to task performance~\cite{11220256}, while value-of-information methods account for the consequences of communication decisions in physical control~\cite{wang_voi_2021}. 
Communication-control co-design further investigates the coupling between wireless networks and control systems~\cite{park_wncs_2018}, and predictive QoS enables autonomous systems to anticipate changes in network conditions~\cite{boban_pqos_2021}. Recent research on PAI and 6G also explores integrating wireless connectivity, intelligent decision-making, and physical actions~\cite{liang_synergetic_2025}. In brain-body-to-everything (B2X) networks, the representative downlink design shares radio resources between control commands and conventional traffic~\cite{liu_b2x_2026}. A communication-aware motion planner can choose a robot's next move using the sensing and communication gains predicted for that move~\cite{mostofi_motion_2009}.
% However, these studies give limited attention to how wireless networks can assess the service available to alternative physical actions and provide action-specific feedback before the AI policy makes its choice.

Building on these advances, a key question is how wireless networks can assess the communication requirements of alternative physical actions and provide feedback in time to influence the agent's current action choice.
\begin{figure*}[t]
    \centering
    \subfloat[PAI-6G architecture]{%
        \includegraphics[width=0.47\textwidth]{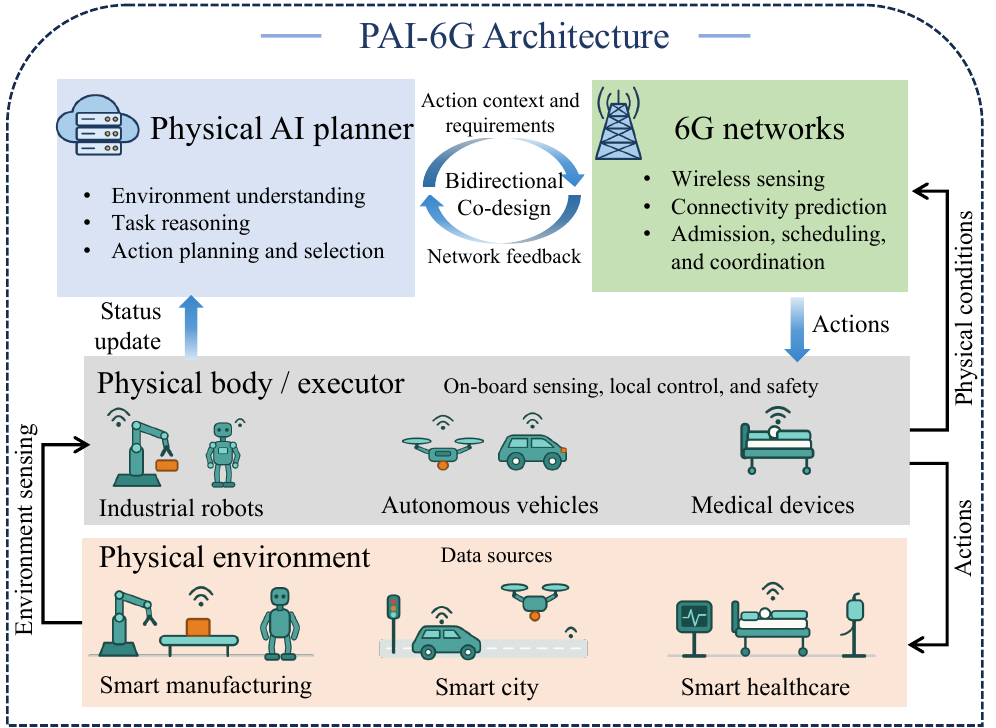}%
        \label{fig:system_elements}}
    \hfill
    \subfloat[Action-native decision and communication flow]{%
        \includegraphics[width=0.5\textwidth]{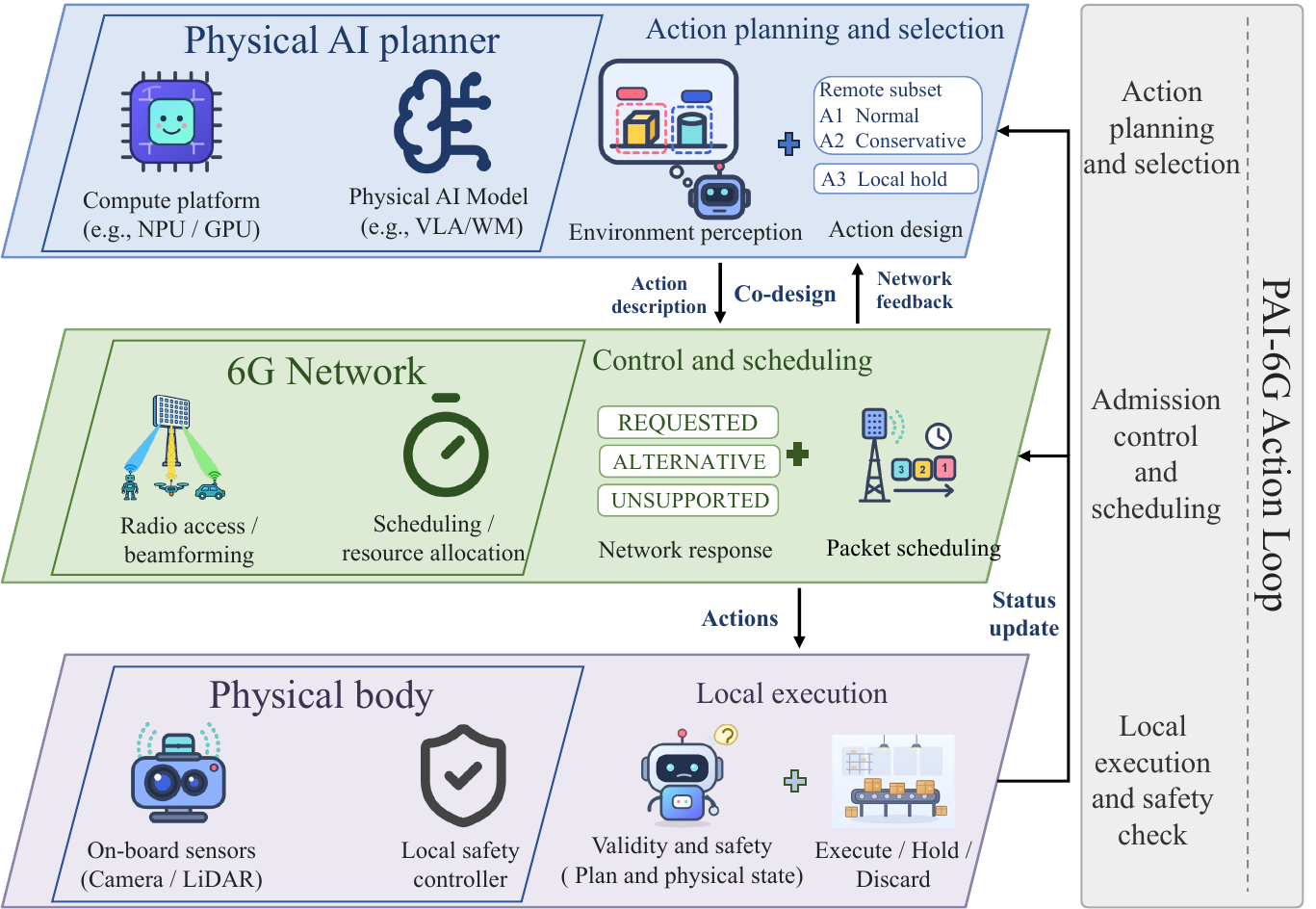}%
        \label{fig:hw_loop}}
\caption{PAI-6G overview: (a) system architecture; (b) action-native decision and communication flow. In (b), WM denotes a world model and NPU denotes a neural processing unit.}
    \label{fig:overview}
\end{figure*}
To address this question, we develop a PAI-native wireless framework for PAI-6G, as illustrated in Fig.~1. Rather than considering communication requirements only after a physical action has been selected, the framework allows PAI agents to describe alternative actions and their communication requirements for network assessment. The wireless network evaluates the communication support available to each alternative and uses this information to guide admission and scheduling. The resulting action-specific feedback enables the agent to retain its preferred action, choose an alternative, or temporarily defer execution based on its objectives and physical conditions.

\section{PAI-6G: Architecture and Bidirectional Capabilities}
As illustrated in Fig.~1(a), PAI-6G connects PAI planning and computation with environment-aware wireless networks and physical agents operating in dynamic environments. PAI agents perceive their surroundings, reason about tasks, and select physical actions, while wireless networks use radio measurements and physical context to support connectivity prediction and network control. The architecture establishes a bidirectional relationship: physical information informs network decisions, while network capabilities influence physical behaviors.

% \begin{figure*}
%     \centering
%     \includegraphics[width=0.9\textwidth]{magazine/fig2_new.pdf}
% \caption{Comparison of connectivity-aware, task-aware, action-aware, and action-native communication capabilities.}
%     \label{fig:evolution}
% \end{figure*}
\begin{table*}[t]
\caption{Representative approaches to physical and network decisions in wireless systems.}
\label{tab:pai6g-comparison}
\centering
\fontsize{8.5}{9.4}\selectfont
\setlength{\tabcolsep}{1.8pt}
\renewcommand{\arraystretch}{1}
\newcommand{\PAIcmpcell}[1]{\begin{tabular}[c]{@{}c@{}}#1\end{tabular}}
\newcommand{\PAIcmphead}[1]{\raisebox{-7.2pt}[0pt][0pt]{\textbf{#1}}}
\begin{tabular*}{\textwidth}{@{\extracolsep{\fill}}ccccc@{}}
\toprule
\PAIcmphead{Approach} &
\PAIcmphead{Information used} &
\multicolumn{2}{c}{\textbf{Agent--network interaction}} &
\PAIcmphead{Decision and timing} \\
\cmidrule(lr){3-4}
& & \textbf{Network support} & \textbf{Physical input} & \\
\midrule
Sensing and edge AI~\cite{11098465} &
Sensor observations &
\PAIcmpcell{Distributed sensing\\and inference} &
Device observations &
\PAIcmpcell{State inference from\\shared observations} \\
\addlinespace[2pt]
Predictive QoS~\cite{boban_pqos_2021} &
\PAIcmpcell{Mobility and network\\measurements} &
Service quality forecast &
Mobility context &
\PAIcmpcell{Adaptation before\\a forecast QoS change} \\
\addlinespace[2pt]
\PAIcmpcell{Vision-aided\\networking~\cite{charan_vision_2021}} &
\PAIcmpcell{Images and radio\\measurements} &
Blockage prediction &
Visual blockage cues &
\PAIcmpcell{Handover preparation\\before blockage} \\
\addlinespace[2pt]
Networked control~\cite{park_wncs_2018} &
\PAIcmpcell{Plant state and\\control requirements} &
\PAIcmpcell{Timely feedback\\and commands} &
Control demand &
\PAIcmpcell{Joint transmission and\\control policy selection} \\
\addlinespace[2pt]
\PAIcmpcell{Wireless and embodied\\intelligence~\cite{liang_synergetic_2025}} &
\PAIcmpcell{Perception, cognition\\and execution} &
\PAIcmpcell{Shared perception\\and computation} &
\PAIcmpcell{Environment and\\agent behavior} &
\PAIcmpcell{Network adaptation during\\perception and action} \\
\addlinespace[2pt]
B2X networks~\cite{liu_b2x_2026} &
\PAIcmpcell{State urgency and\\control commands} &
\PAIcmpcell{State updates and\\command delivery} &
State-update urgency &
\PAIcmpcell{Downlink scheduling of\\commands and other traffic} \\
\addlinespace[2pt]
\PAIcmpcell{Communication-aware\\motion planning~\cite{mostofi_motion_2009}} &
\PAIcmpcell{Estimated link quality\\and sensing gain} &
Sensor data exchange &
\PAIcmpcell{Candidate robot\\position} &
\PAIcmpcell{Next position by\\predicted gain} \\
\addlinespace[2pt]
\PAIcmpcell{\textbf{Action-native coordination}\\\textbf{(this work)}} &
\PAIcmpcell{Candidate actions\\and delivery windows} &
\PAIcmpcell{Per-candidate\\service assessment} &
\PAIcmpcell{Action-specific demand\\and task consequences} &
\PAIcmpcell{Action commitment after\\per-candidate feedback} \\
\bottomrule
\end{tabular*}
\end{table*}

\subsection{6G for Physical AI}
Network-assisted sensing can extend PAI's environmental awareness beyond what individual agents can observe. Wireless sensing and positioning can provide information and observations about surrounding objects, motion, and environmental changes, complementing local cameras and other on-board sensors~\cite{liu_isac_2022,11098465}. Sharing observations across distributed devices can also help agents account for objects or events outside their immediate field of view, supporting a more comprehensive understanding of the physical environment.

Moreover, 6G networks can support distributed intelligence across physical devices and remote computing platforms. 
Multi-modal perception, reasoning, and action planning may involve computationally demanding AI models, such as VLA~\cite{kim_openvla_2025}, that cannot always run entirely on resource-constrained devices.
Wireless connectivity enables agents to access distributed computing resources and exchange task-relevant information, while the placement of AI functions depends on communication delay, computing availability, and task requirements.
Time-critical physical control can remain local, allowing network-supported intelligence and on-board execution to operate at different timescales.

Network capabilities can also inform how PAI agents act. Coverage predictions, available communication resources, and expected delivery performance can influence action timing, coordination among agents, and the choice of physical actions~\cite{boban_pqos_2021}. For example, an agent may adapt its planned movement when connectivity is expected to deteriorate, or choose an alternative action whose communication requirements can be supported. In this way, wireless networks contribute to physical decision-making rather than only transmitting observations and commands.

% Wireless sensing can provide information about surrounding objects, motion, and environmental changes, complementing local observations~\cite{liu_isac_2022}. Communication enables Physical AI systems to share these observations and coordinate physical actions, supporting broader environmental awareness~\cite{liang_synergetic_2025}.

% Beyond providing environmental information, the network can inform physical decisions through feedback on available communication services~\cite{boban_pqos_2021}. At an action decision, the AI policy can consider several remote alternatives with different delivery requirements. Network feedback on the service available to each candidate can help the policy retain a preferred action, choose a more delay-tolerant alternative, or temporarily hold.

\subsection{Physical AI for 6G}
PAI can enhance wireless network operation by bringing environmental understanding and predictive reasoning into network decisions. Radio propagation depends on physical factors such as surrounding geometry, moving objects, and blockage conditions. PAI-based perception and reasoning can interpret these factors from environmental observations, complementing conventional channel measurements with information about the physical conditions underlying connectivity changes. Such understanding provides additional context for adapting wireless network operation.

Environmental reasoning can further support predictive and coordinated network control. 
For example, knowledge of an approaching obstacle or a vehicle's expected trajectory can help anticipate link degradation and inform beam management or handover preparation~\cite{charan_vision_2021}, as well as coordination among network nodes.
When multiple nodes operate in the same environment, their network decisions may interact through interference and shared resources. PAI can support cooperative decision-making that accounts for predicted environmental changes and the effects of network control actions.

PAI agents can also contribute task and action information to wireless network decisions. Their planned movements and alternative physical actions can indicate where and when communication support will be needed, while action requirements and consequences reveal the importance of timely and reliable delivery. This information complements conventional QoS requirements and network measurements, allowing admission, scheduling, and resource allocation to account for the physical actions being supported~\cite{gatsis_opportunistic_2015,liu_b2x_2026}. This provides a direct connection between Physical AI reasoning and action-aware network operation.

\subsection{Bidirectional PAI-6G Coordination}
The aforementioned capabilities connect the two processes with complementary information. PAI agents understand task objectives, environmental conditions, and possible actions, while wireless networks assess connectivity and manage communication resources. Environmental observations and physical action requirements can inform network decisions, whereas network sensing, connectivity predictions, and communication feedback can guide physical planning and action selection. Their interaction enables physical intelligence and wireless network capabilities to adapt to one another.

Such coordination spans multiple timescales, from longer-term planning and predictive network control to decisions about the next physical action~\cite{zou_telecom_world_models_2026}. In this article, we focus on an action-native mechanism at the current action-decision timescale. PAI agents expose the communication requirements of alternative actions for network assessment, while action-specific feedback informs their choice before an action is selected. The following sections examine the action-native network design principles and the corresponding coordination of network decisions, physical action selection, and execution.

\section{Action-Native Network Design}

Existing wireless designs connect communication decisions to task relevance, control requirements, and predicted network performance. Table~\ref{tab:pai6g-comparison} compares representative approaches and their roles in Physical AI-6G co-design. However, agents pursuing the same task may consider physical actions with different communication requirements and consequences of delivery failure. Action-native design makes these alternatives available for network assessment before action selection, allowing candidate-specific feedback to inform the agent's decision.

% Connectivity-aware design uses data-flow requirements and channel information to guide transmission and scheduling. Task-aware communication further considers how information delivery contributes to inference or control~\cite{11220256,wang_voi_2021}. Action-aware design incorporates the requirements and consequences of physical actions into communication decisions. Action-native design extends this interaction to alternative actions under consideration, allowing candidate-specific network feedback to influence the current action choice. These approaches describe complementary capabilities rather than mutually exclusive network architectures.
% Table~\ref{tab:pai6g-comparison} compares representative
% research approaches in terms of their information basis,
% enabling roles, and coordination mechanism between physical
% intelligence and wireless networks.

\subsection{Physical Actions as Network Inputs}

Action-native design introduces descriptions of candidate physical actions as inputs to wireless network decisions. A candidate may represent a maneuver, a short action sequence, or another policy-level choice with identifiable communication requirements.
For example, an action chunk consists of a bounded sequence of control targets. The PAI agent can compare such alternatives before selecting an action, while high-rate physical control remains local.

Before action selection, PAI provides compact descriptions of candidates requiring network support. These descriptions can include action and plan identity, requested QoS, useful delivery windows, the consequences of delayed or failed delivery, physical dependencies, and uncertainty in the reported information. Alternative actions and fallback options provide additional context for network assessment. The network uses the reported information without requiring detailed sensor observations or access to the agent's local safety logic. An alternative such as a local hold remains available to the agent without requiring network admission.

\begin{figure*}
    \centering
    \includegraphics[width=0.9\textwidth]{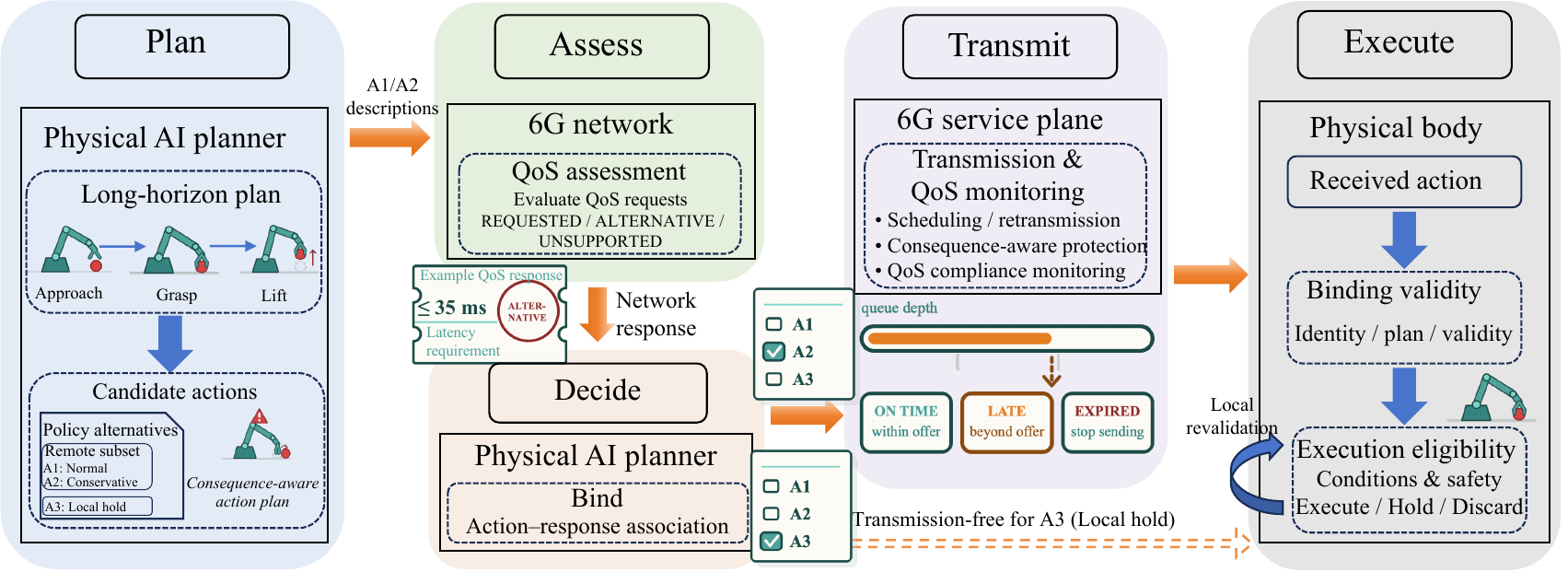}
\caption{Action-native coordination across candidate assessment, action selection, wireless transmission, and local execution.}
    \label{fig:codesign}
\end{figure*}

\subsection{Action-Specific Requirements and Consequences}

Communication requirements and physical action constraints are related but distinct. Requested QoS specifies the desired communication performance, such as latency and reliability, whereas an action's useful delivery window indicates how long the delivered information can still support the intended physical action. The consequences of delayed, lost, or duplicate delivery also depend on the action and its physical context. These properties provide information beyond conventional QoS targets and can inform admission, scheduling, packet prioritization, and retransmission decisions.

For example, consider an action with an accepted latency target of 20~ms and a useful delivery window of 50~ms, measured from the same time origin. Delivery at 24~ms misses the agreed QoS target but may still be useful if the physical conditions remain suitable. Conversely, delivery within 20~ms can meet the QoS target even when the physical conditions required for execution no longer hold. Thus, communication performance and physical execution validity are separate assessments. Action descriptions can inform network decisions, while the current physical state and execution constraints remain under local control.

\subsection{Candidate-Specific Feedback for Action Selection}

The distinguishing feature of action-native design lies in how network information affects physical action selection. Action-aware transmission control can adapt communication treatment to the requirements of an action already selected by the agent. In action-native coordination, the network instead assesses the communication support available to multiple candidate actions before the agent commits to one. The resulting candidate-specific feedback lets the agent compare network capabilities with task objectives and physical conditions.

The agent can use a connectivity forecast to compare actions locally. A fresh network assessment can add information when the forecast omits competing traffic or a scheduling option available for a particular candidate. Only a selected action that requires network support proceeds to admission and transmission. The agent retains control over which action to take.

\section{Action-Native PAI-6G Co-Design}

Fig.~\ref{fig:codesign} illustrates the action-native interaction across four stages: planning, network assessment, transmission, and physical execution. PAI provides alternative actions and their communication requirements, while the 6G network assesses the available communication support and returns action-specific feedback. 
The agent then selects an action. If the selected action requires network support, it proceeds to wireless transmission, while physical execution remains subject to local validity and safety checks.

\subsection{Candidate Actions and Network Assessment}
At the current action decision, the PAI agent considers three alternatives, as shown in Fig.~1(b). A1 is a normal lift with a short useful delivery window, while A2 is a conservative lift that tolerates slower delivery. In the running example, A2 uses a shorter motion segment followed by local re-observation. A3 is a local hold that temporarily defers execution. Only A1 and A2 require network assessment; A3 remains available without requesting network admission.

Before selecting an action, the agent submits descriptions of A1 and A2 containing their requested QoS and relevant physical action information. The network evaluates each candidate against available communication resources and estimated delivery performance. This assessment allows different actions to receive different network responses without requiring simultaneous admission or transmission of all alternatives.

\subsection{Network Feedback and Action Selection}

The network returns candidate-specific feedback following its QoS assessment, as illustrated in Fig.~2. Three response categories are considered: REQUESTED indicates that the requested QoS is assessed as feasible, ALTERNATIVE specifies feasible QoS conditions different from the original request, and UNSUPPORTED indicates that suitable communication support has not been identified for the candidate. These categories describe network assessment outcomes rather than standardized signaling procedures, resource reservations, or delivery guarantees.

Each response identifies the candidate action to which it applies. REQUESTED and ALTERNATIVE responses specify the assessed QoS conditions and their validity interval. These conditions reflect estimated network capabilities rather than guaranteed delivery outcomes. Assessing multiple alternatives does not require reserving resources for every candidate; admission and scheduling apply to the action ultimately selected by the agent.

The PAI agent compares these responses with its task objectives and current physical conditions. 
For example, A1 may request a 20-ms delivery target, while an ALTERNATIVE response indicates that a 35-ms target is feasible.
The agent can evaluate whether the revised conditions remain suitable for A1, compare them with the communication support available to A2, or choose the local hold A3. The network assesses achievable communication conditions, while the agent retains authority over physical action selection. Section V presents a proof of concept with three predefined actions. At the pre-lift decision, the action-native policy uses the network's assessments to select a supported lift action when service is available and holds locally during an outage.

\subsection{Action Delivery and Local Execution}

After selecting A1 or A2 and accepting applicable QoS conditions, the agent associates the selected action with the accepted QoS conditions and current plan. This association lets the receiver verify that the network assessment matches the transmitted action and the current plan. A3 follows the local hold path without transmitting a physical action command.

Upon receiving the selected action, the local executor checks its identity, plan consistency, response association, and validity period. It independently verifies physical preconditions and safety constraints before actuation and prevents executing outdated or duplicate commands. Depending on these checks, the executor may execute the action, hold it for revalidation, or discard it and invoke a local fallback. Meeting the accepted QoS conditions does not, by itself, establish physical execution eligibility.
Network monitoring records whether the accepted communication conditions were met, while execution feedback indicates whether the action was executed, held, or discarded. These outcomes can inform subsequent network assessments and physical decisions, including re-observation and re-planning when the environment or task state changes.

\subsection{Decision Timescales and Assessment Reuse}

PAI-6G coordination operates across different timescales. Longer-term physical planning and network control may use environmental predictions and connectivity forecasts, whereas action-native coordination requires candidate-specific feedback before the current physical action is selected. Candidate preparation, signaling, network assessment, and feedback must therefore fit within the available decision interval. High-rate physical control and safety responses remain local.

Previously obtained network assessments may be reused when their validity intervals, associated actions, and plan context remain applicable. Reuse reduces assessment overhead, but changes in network conditions or the physical plan may require a fresh evaluation. If suitable feedback is unavailable before the current decision deadline, the agent may choose A3 and reassess the task after obtaining updated information. A response received too late cannot alter an already committed action, although it may inform a subsequent decision.

\section{Case Study: Action-Native Coordination for Robotic Manipulation}
The ManiSkill 3 PickCube-v1 task provides a controlled setting for evaluating action-native coordination at physical action decisions~\cite{tao_maniskill3_2025}. The network intervention occurs immediately before the lift, following a common approach-and-grasp sequence. All methods share the initial physical conditions, controller, local execution checks, safety settings, and episode deadline. They differ in transmission control and, crucially, in whether candidate-specific network feedback can influence the action selected at this decision. Consequently, their subsequent physical actions and task outcomes may differ.

\subsection{Method Design and Stress Model}

The Static and Action-aware baselines both select A1 at the designated pre-lift decision under the same resource and retransmission budgets.
Static uses a fixed retransmission rule, whereas Action-aware suppresses retransmissions predicted to arrive beyond A1's useful delivery window.
Both avoid transmitting action payloads during known network unavailability.
Neither uses candidate-specific network feedback to change the physical action selected at this decision.

By contrast, Action-native submits A1's and A2's descriptions and communication requirements for candidate-specific network assessment.
The resulting action-specific network responses inform the policy's choice among A1, A2, and the local hold A3 before action transmission.

Network conditions are modeled using a service-stress parameter $s\in[0,1]$, which determines the probabilities of good (G), degraded (D), and temporarily unavailable (U) communication at the designated pre-lift decision:
\begin{equation}
P_G=(1-s)^2,\qquad P_D=2s(1-s),\qquad P_U=s^2.
\end{equation}
As $s$ increases, G becomes less likely and U more likely, while D is most frequent at intermediate stress levels.
This model provides controlled network conditions for comparing the three designs.

The modeled delivery parameters remain fixed within each network state.
Under G, both A1 and A2 can be delivered within their useful delivery windows.
Under D, the modeled latency exceeds A1's useful delivery window but remains within A2's.
Thus, increasing $s$ changes the occurrence probabilities of the network states rather than their delivery parameters.

Each method is evaluated over 100 scheduled episodes at every stress level, with failures and timeouts included in the evaluation.
Matched network random draws are used for corresponding realizations across methods and stress levels.
Stress-dependent thresholds map these draws to G, D, or U, ensuring comparable network states across methods at each stress level.

\begin{figure*}[t]
\centering
% \begin{minipage}{0.96\textwidth}
%   \centering
%   \includegraphics[width=0.8\linewidth]{fig4_assets/fig4a_mechanism.pdf}
%   \par\smallskip
%   {\footnotesize\textbf{(a)} Service-informed pre-lift decision\par}
% \end{minipage}

\begin{minipage}[t]{0.32\textwidth}
  \centering
  \includegraphics[width=\linewidth]{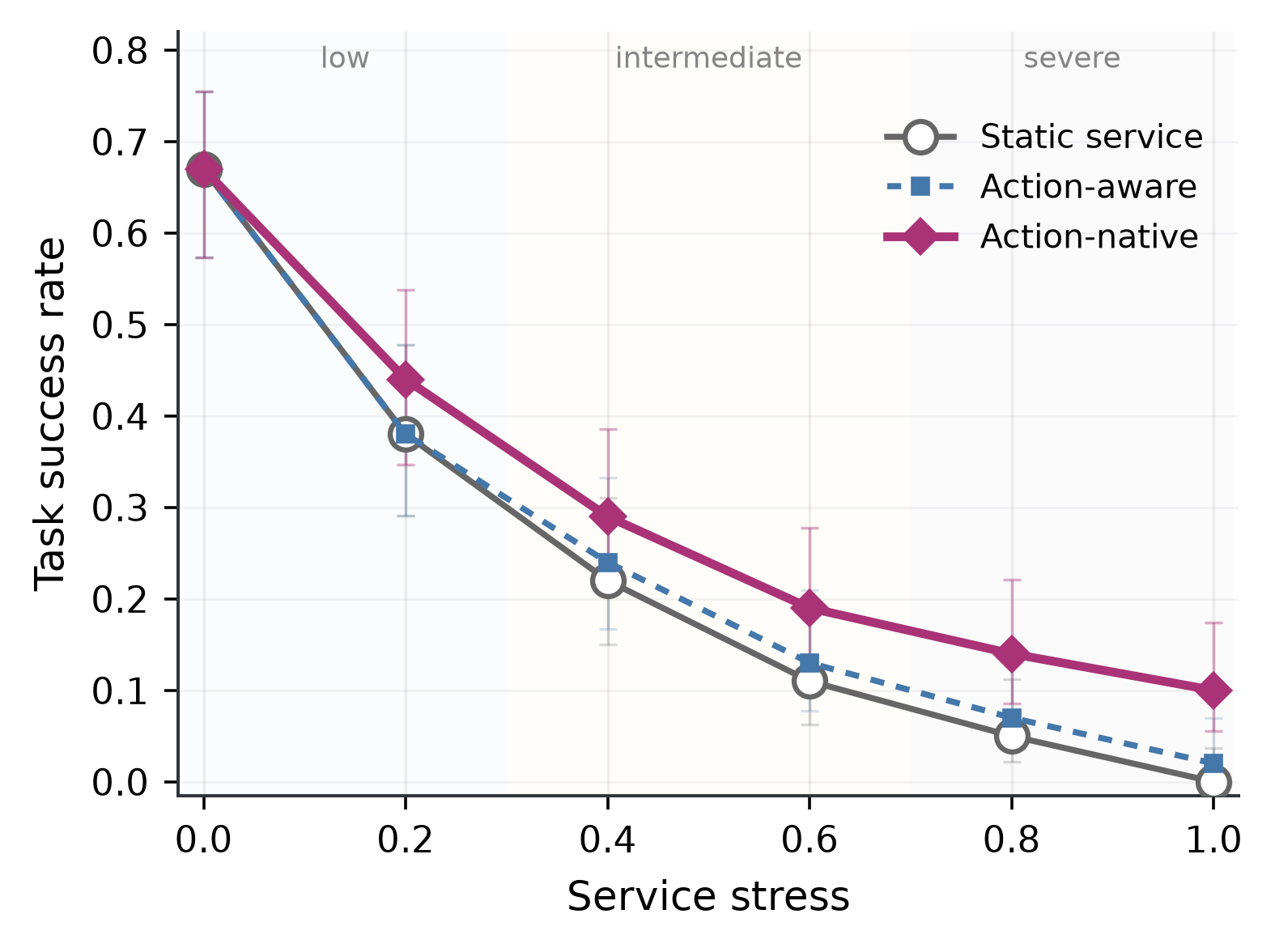}
  \par\smallskip
  {\footnotesize\textbf{(a)} Task success under service stress\par}
\end{minipage}\hfill
\begin{minipage}[t]{0.32\textwidth}
  \centering
  \includegraphics[width=\linewidth]{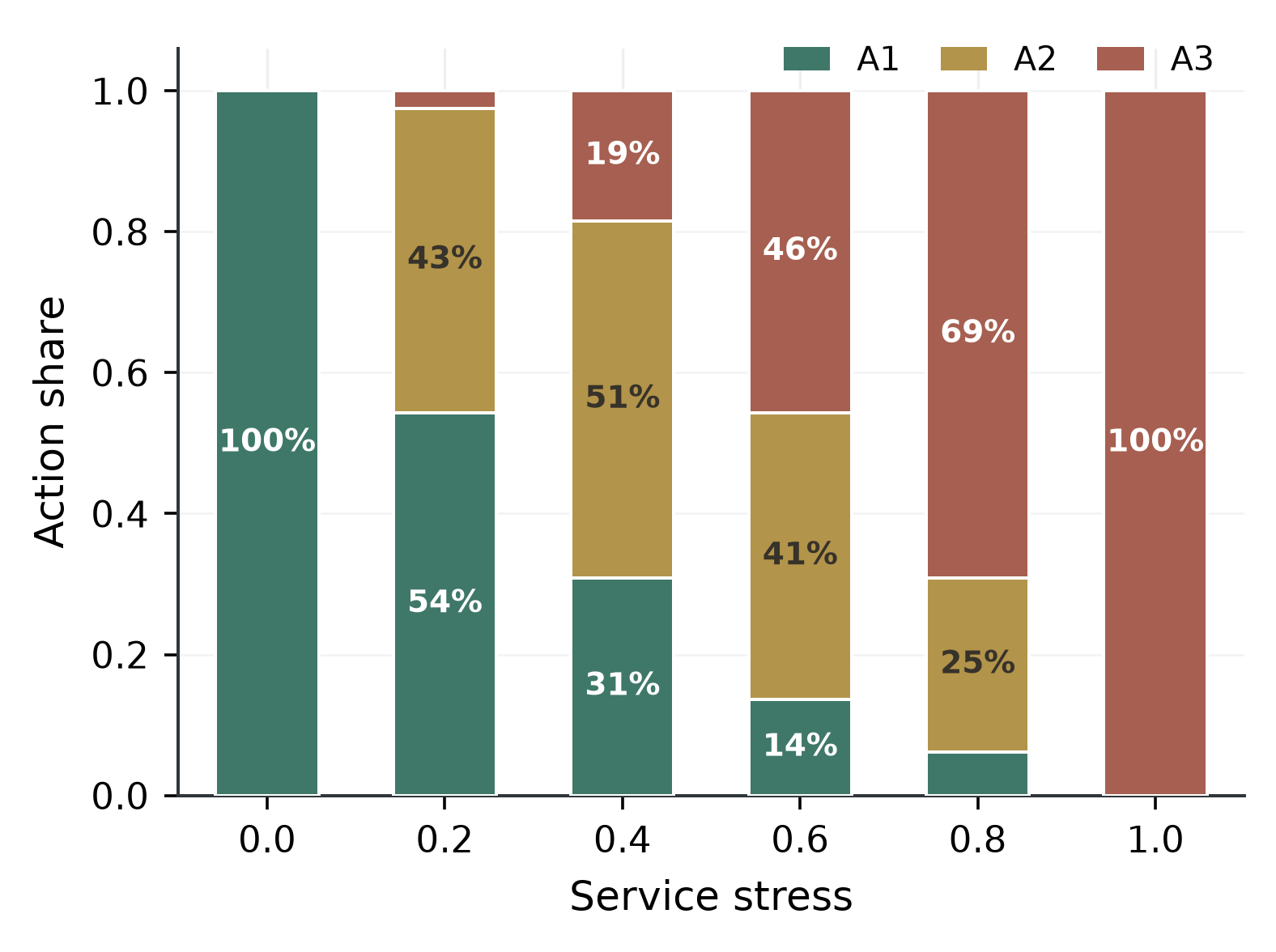}
  \par\smallskip
  {\footnotesize\textbf{(b)} Action-native action mix\par}
\end{minipage}\hfill
\begin{minipage}[t]{0.32\textwidth}
  \centering
  \includegraphics[width=\linewidth]{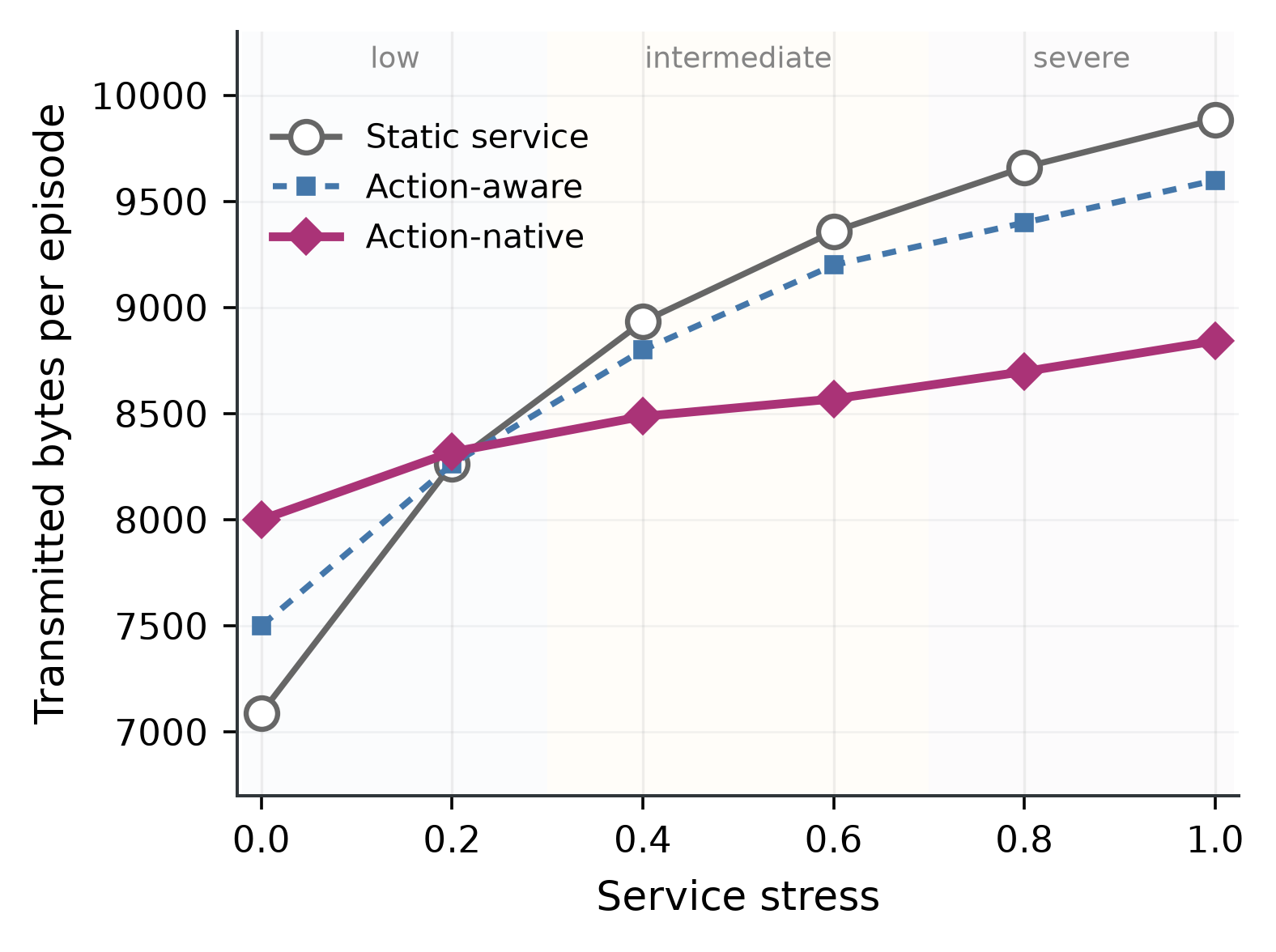}
  \par\smallskip
  {\footnotesize\textbf{(c)} Modeled transmitted bytes\par}
\end{minipage}
\caption{Results under service stress:
(a) task success rate;
(b) Action-native action shares conditional on reaching the
pre-lift decision;
(c) modeled transmitted bytes per scheduled episode.}
\label{fig:case-study}
\end{figure*}

\subsection{Designated Pre-Lift Decision}

The designated pre-lift decision tests whether network feedback can change the physical action selected, rather than only the transmission control applied to A1.
Under D, the fixed-A1 baselines retain A1 at this decision and may subsequently hold or re-plan if execution cannot proceed.
In contrast, Action-native can select A2 when the available communication support meets its requirements, or choose A3 when neither A1 nor A2 is supported.
This adaptation occurs before action transmission, while all delivered actions remain subject to the same local execution checks.

Under U, network communication remains unavailable for 100 ms after the designated decision and then recovers to D.
Selecting A3 allows the agent to hold locally and re-observe its physical state during this interval.
Once communication support recovers, the policy makes a new decision using the updated physical state.
A3 therefore represents temporary deferral rather than task abandonment, and all methods remain subject to the same deadline.

\subsection{Performance under Controlled Service Stress}

Fig.~3(a) reports task-success rates over 100 scheduled episodes per method and stress level, counting failures and timeouts as unsuccessful under the common 7.5-s deadline.
Error bars show pointwise 95\% Wilson confidence intervals.
All three methods have the same observed success rate at $s=0$, while Action-native achieves a higher observed success rate than both fixed-A1 baselines at every evaluated nonzero stress level.
These outcomes reflect the combined effects of candidate assessment, network feedback, and adaptive action selection.

Fig.~3(b) shows the distribution of A1, A2, and A3 selected by Action-native, conditional on reaching the designated pre-lift decision.
A1 dominates under favorable network conditions, A2 becomes more frequent as degraded conditions increase, and A3 dominates when temporary unavailability is prevalent.
This shift illustrates how candidate-specific network feedback influences the current physical action choice.
Unlike the conditional action shares in Fig.~3(b), Fig.~3(a) evaluates task-success rates over all scheduled episodes, including subsequent re-planning and execution.

Fig.~3(c) reports the mean modeled transmitted bytes per scheduled episode, including failures and timeouts.
The accounting includes action payloads and retransmissions, signaling for candidate descriptions, network responses, and action-response association, as well as common-prefix and subsequent re-planning traffic.
Selecting A3 avoids an action payload at the designated decision, although subsequent network transmissions and control signaling may still occur.
This metric measures transmitted byte volume rather than airtime, energy consumption, or spectral efficiency.

At low stress, Action-native incurs additional coordination overhead while A1 is frequently selected and alternative-action feedback provides limited benefit.
From $s=0.4$ onward, however, Action-native uses fewer modeled transmitted bytes per scheduled episode than either fixed-A1 baseline.
This difference reflects the combined effects of changes in selected action payloads and subsequent transmission attempts, after accounting for the signaling overhead of action-native coordination.

\section{Challenges and Opportunities}

Realizing PAI-6G requires physical-world intelligence to inform wireless network operation, while network capabilities support physical perception, decision-making, and action. This integration raises challenges in environmental modeling, action representation, timely network feedback, multi-agent coordination, and trustworthy operation.

\subsection{Physical-World Intelligence for Wireless Network Control}

Environment-aware network operation requires models that relate wireless conditions to the underlying physical environment. Radio measurements, wireless sensing, and external observations can provide complementary information about surrounding geometry, moving objects, and potential blockage. However, these information sources differ in coverage, update rate, and uncertainty. A key challenge is building physical-environment representations that support connectivity prediction and network decisions without fully reconstructing the surrounding scene.

Environmental understanding should also translate into effective network control. For example, anticipating a blockage can inform when to adjust beams, prepare a handover, or coordinate resources across network nodes. Such decisions must account for radio conditions, interference, and network constraints. Moreover, complex environmental reasoning may operate at slower timescales than wireless control, motivating hierarchical architectures that connect predictive intelligence with timely network adaptation. Maintaining reliable decisions under prediction errors and changing physical conditions remains an important research direction.

\subsection{Action Representation and Uncertainty}

Action-native coordination depends on PAI descriptions of candidate actions, including useful delivery windows, physical dependencies, and the consequences of delayed or failed delivery. These descriptions may inherit uncertainty from environmental perception, task reasoning, and predicted action outcomes, particularly when multi-modal AI models generate alternative actions. Calibrating the reported requirements and their confidence using simulation, execution histories, and updated observations is important for reliable network assessment.

The granularity of action descriptions presents a trade-off between decision relevance and information overhead. Fine-grained representations can distinguish actions with different physical consequences but may introduce excessive signaling, computational cost, or poorly calibrated estimates. Coarse descriptions reduce overhead but may conceal differences relevant to network admission and scheduling. Developing compact representations that preserve network-relevant action information while adapting to changing physical conditions remains an open challenge.

\subsection{Timely and Reliable Network Feedback}

When the agent needs a fresh assessment, the candidate descriptions must reach the network in time for it to assess them and return feedback before the agent selects an action. Meanwhile, mobility, interference, and changing network load can invalidate an assessment before it is used. Deciding when to refresh candidate-specific feedback, when to reuse an existing assessment, and how much assessment overhead is justified requires balancing feedback timeliness, accuracy, and signaling cost. For example, evaluation could track the on-time task completion rate, bytes transmitted across all attempts per on-time completion, and the fraction of candidates submitted for fresh assessment whose replies have reached the agent and are still valid at action selection.

The reliability of network feedback is equally important. Overly optimistic QoS estimates may lead Physical AI to select actions whose communication requirements cannot subsequently be met, whereas overly conservative estimates may exclude suitable alternatives. Network assessment therefore needs to account for uncertainty in predicted delivery performance and changing wireless conditions. Calibrating action-specific feedback against observed network performance is essential for reliable physical decision-making.

\subsection{Multi-Agent and Network Coordination}

Multiple Physical AI agents may compete for shared wireless resources while interacting within the same physical environment. Their candidate actions can impose coupled communication demands, and independently supported actions may be physically incompatible when executed together. Coordinating alternative actions across agents therefore requires considering resource contention, action dependencies, and the timing of physical interactions rather than assessing each communication request in isolation.

Coordination also extends to the wireless network itself. Decisions made by different network nodes, including beam management, handover preparation, and resource allocation, can interact through interference and shared network resources. Environmental predictions and Physical AI action information may help coordinate these decisions, but distributed controllers must operate with incomplete observations and limited signaling time. Scalable mechanisms are needed to connect network-level coordination with multi-agent physical decisions while preserving agents' authority over physical execution.

\subsection{Trust, Privacy, and Physical Safety}

Bidirectional coordination introduces trust concerns for both PAI agents and wireless networks. Agents may report exaggerated action urgency or consequences to obtain network resources, while inaccurate or manipulated network feedback may distort physical action selection. Moreover, action descriptions and environmental observations can reveal sensitive information about physical states, task objectives, or planned movements. These risks call for mechanisms that establish the origin, integrity, and freshness of exchanged information while limiting unnecessary disclosure.

Compact action descriptions, authenticated feedback, and short-lived action-response associations can support trustworthy coordination. 
However, reliable communication and valid network assessments do not establish that an action remains physically safe or appropriate.
Local execution checks must therefore remain independent of network admission and QoS compliance. A key challenge is combining trustworthy network interaction with physical safety assurance without exposing detailed environmental information or compromising decision timeliness.

\section{Conclusion}

This article has presented PAI-6G as a paradigm that brings physical-world understanding and action-oriented intelligence into wireless network design and operation.
Under this vision, integrated sensing, communication, and computing can support PAI's perception and coordinated actions, while PAI can contribute environmental reasoning and action information to predictive network control and coordination.
As a key design mechanism, we developed an action-native framework where alternative physical actions and their communication requirements guide network assessment, admission, and scheduling.
The network returns action-specific feedback to inform the agent's choice before it commits to an action.
In a controlled robotic manipulation case study, the framework achieved higher observed task-success rates than fixed-action baselines at all evaluated nonzero stress levels, with fewer modeled transmitted bytes per scheduled episode from $s=0.4$ onward.
These results illustrate the potential of coordinating physical action selection with wireless network decisions, while further advances in environmental intelligence, action representation, timely feedback, multi-agent coordination, and trustworthy interaction will be essential for realizing PAI-6G.

\bibliographystyle{IEEEtran}
\bibliography{references}

@article{charan_vision_2021,
  author  = {Gouranga Charan and Muhammad Alrabeiah and Ahmed Alkhateeb},
  title   = {Vision-Aided {6G} Wireless Communications: Blockage Prediction and Proactive Handoff},
  journal = {IEEE Trans. Veh. Technol.},
  volume  = {70},
  number  = {10},
  pages   = {10193--10208},
  month   = oct,
  year    = {2021},
  doi     = {10.1109/TVT.2021.3104219}
}

@article{liu_isac_2022,
  author  = {Fan Liu and Yuanhao Cui and Christos Masouros
             and Jie Xu and Tony Xiao Han and Yonina C. Eldar
             and Stefano Buzzi},
  title   = {Integrated Sensing and Communications:
             Toward Dual-Functional Wireless Networks for {6G} and Beyond},
  journal = {IEEE J. Sel. Areas Commun.},
  volume  = {40},
  number  = {6},
  pages   = {1728--1767},
  month   = jun,
  year    = {2022},
  doi     = {10.1109/JSAC.2022.3156632}
}

@article{park_wncs_2018,
  author  = {Pangun Park and Sinem Coleri Ergen and Carlo Fischione
             and Chenyang Lu and Karl Henrik Johansson},
  title   = {Wireless Network Design for Control Systems: A Survey},
  journal = {IEEE Commun. Surveys Tuts.},
  volume  = {20},
  number  = {2},
  pages   = {978--1013},
  year    = {2018},
  doi     = {10.1109/COMST.2017.2780114}
}

@article{gatsis_opportunistic_2015,
  author  = {Konstantinos Gatsis and Miroslav Pajic
             and Alejandro Ribeiro and George J. Pappas},
  title   = {Opportunistic Control Over Shared Wireless Channels},
  journal = {IEEE Trans. Autom. Control},
  volume  = {60},
  number  = {12},
  pages   = {3140--3155},
  month   = dec,
  year    = {2015},
  doi     = {10.1109/TAC.2015.2416922}
}

@inproceedings{kim_openvla_2025,
  author    = {Moo Jin Kim and Karl Pertsch and Siddharth Karamcheti
               and Ted Xiao and Ashwin Balakrishna and Suraj Nair
               and Rafael Rafailov and Ethan P. Foster
               and Pannag R. Sanketi and Quan Vuong and Thomas Kollar
               and Benjamin Burchfiel and Russ Tedrake and Dorsa Sadigh
               and Sergey Levine and Percy Liang and Chelsea Finn},
  title     = {{OpenVLA}: An Open-Source Vision-Language-Action Model},
  booktitle = {Proc. 8th Conf. Robot Learning ({CoRL})},
  series    = {Proceedings of Machine Learning Research},
  volume    = {270},
  pages     = {2679--2713},
  year      = {2025},
  archiveurl = {https://proceedings.mlr.press/v270/kim25c.html},
}

@article{boban_pqos_2021,
  author  = {Mate Boban and Marco Giordani and Michele Zorzi},
  title   = {Predictive Quality of Service:
             The Next Frontier for Fully Autonomous Systems},
  journal = {IEEE Netw.},
  volume  = {35},
  number  = {6},
  pages   = {104--110},
  month   = nov,
  year    = {2021},
  doi     = {10.1109/MNET.001.2100237}
}

@article{11098465,
  author  = {Zhiyan Liu and Xu Chen and Hai Wu
             and Zhanwei Wang and Xianhao Chen
             and Dusit Niyato and Kaibin Huang},
  title   = {Integrated Sensing and Edge {AI}: Realizing Intelligent Perception in {6G}},
  journal = {IEEE Commun. Surveys Tuts.},
  volume  = {28},
  pages   = {2725--2770},
  year    = {2026},
  doi     = {10.1109/COMST.2025.3592989}
}

@IEEEtranBSTCTL{mainV4ComMagControl,
  CTLuse_forced_etal       = {yes},
  CTLmax_names_forced_etal = {10},
  CTLnames_show_etal       = {1}
}

@article{liu_embodied_2025,
  author  = {Huaping Liu and Di Guo and Angelo Cangelosi},
  title   = {Embodied Intelligence: A Synergy of Morphology, Action, Perception and Learning},
  journal = {ACM Comput. Surv.},
  volume  = {57},
  number  = {7},
  pages   = {1--36},
  month   = mar,
  year    = {2025},
  doi     = {10.1145/3717059},

}

@article{liang_synergetic_2025,
  author        = {Hongtao Liang and Yihe Diao and Yuhang Wu and Fuhui Zhou and Qihui Wu},
  title         = {Synergetic Empowerment: Wireless Communications Meets Embodied Intelligence},
  journal       = {IEEE Commun. Mag.},
  year          = {2026},
  volume        = {64},
  number        = {11},
  pages         = {309--316},
  month         = nov,
  doi           = {10.1109/MCOM.001.2500569},
  eprint        = {2509.10481},
  archiveprefix = {arXiv},
  primaryclass  = {cs.NI},
  archiveurl    = {https://arxiv.org/abs/2509.10481},

}

@misc{liu_b2x_2026,
  author        = {Yuanwei Liu and Xu Gan and Zhaolin Wang and Chongjun Ouyang and Hao Jiang and Zongyao Zhao and Kaibin Huang and Robert Schober},
  title         = {{B2X} Networks: Joint Design of Communication and Control for Embodied Intelligence},
  year          = {2026},
  eprint        = {2607.00537},
  archiveprefix = {arXiv},
  primaryclass  = {eess.SP},
  archiveurl    = {https://arxiv.org/abs/2607.00537},
  note = {{arXiv:2607.00537}}
}

@ARTICLE{11220256,
  author={Liu, Sige and Li, Nan and Deng, Yansha and Quek, Tony Q. S.},
    journal = {IEEE J. Sel. Areas Commun.},
  title={Goal-Oriented Semantic Communication for Wireless Visual Question Answering}, 
  year={2025},
  volume={43},
  month = dec,
  number={12},
  pages={4247-4261},
  doi={10.1109/JSAC.2025.3623184}}

@inproceedings{wang_voi_2021,
  author    = {Siyi Wang and Qingchen Liu and Precious Ugo Abara and John S. Baras and Sandra Hirche},
  title     = {Value of Information in Networked Control Systems Subject to Delay},
  booktitle = {Proc. 60th IEEE Conf. Decision and Control (CDC)},
  pages     = {1275--1280},
  month     = dec,
  year      = {2021},
  doi       = {10.1109/CDC45484.2021.9683717}
}

@inproceedings{tao_maniskill3_2025,
  author    = {Stone Tao and Fanbo Xiang and Arth Shukla and Yuzhe Qin and Xander Hinrichsen and Xiaodi Yuan and Chen Bao and Xinsong Lin and Yulin Liu and Tse-Kai Chan and Yuan Gao and Xuanlin Li and Tongzhou Mu and Nan Xiao and Arnav Gurha and Viswesh Nagaswamy Rajesh and Yong Woo Choi and Yen-Ru Chen and Zhiao Huang and Roberto Calandra and Rui Chen and Shan Luo and Hao Su},
  title     = {Demonstrating {GPU} Parallelized Robot Simulation and Rendering for Generalizable Embodied {AI} with {ManiSkill3}},
  booktitle = {Proc. Robotics: Science and Systems (RSS)},
  year    = {2025},
  month     = jun,
  archiveurl = {https://www.roboticsproceedings.org/rss21/p021.html},
  doi       = {10.15607/RSS.2025.XXI.021},
}

@article{mostofi_motion_2009,
  author  = {Yasamin Mostofi},
  title   = {Decentralized Communication-Aware Motion Planning in Mobile Networks: An Information-Gain Approach},
  journal = {J. Intell. Robot. Syst.},
  year    = {2009},
  volume  = {56},
  number  = {1--2},
  pages   = {233--256},
  doi     = {10.1007/s10846-009-9335-9}
}

@misc{zou_telecom_world_models_2026,
  author = {Hang Zou and Yuzhi Yang and Lina Bariah and Yu Tian and Yuhuan Lu and Bohao Wang and Anis Bara and Brahim Mefgouda and Hao Liu and Yiwei Tao and Sergy Petrov and Salma Cheour and Nassim Sehad and Sumudu Samarakoon and Chongwen Huang and Samson Lasaulce and Mehdi Bennis and M{\'e}rouane Debbah},
  title  = {Telecom World Models: Unifying Digital Twins, Foundation Models, and Predictive Planning for {6G}},
  year   = {2026},
  eprint = {2604.06882},
  archiveprefix = {arXiv},
  archiveurl = {https://arxiv.org/abs/2604.06882},
  note = {{arXiv:2604.06882}}
}

\end{document}